\PassOptionsToPackage{unicode}{hyperref}
\PassOptionsToPackage{hyphens}{url}
\documentclass[twocolumn]{article}
\usepackage{xcolor}
\usepackage{authblk}
\usepackage{amsmath,amssymb}
\usepackage{float}
\usepackage{tabularx}
\usepackage{changepage}
\usepackage{booktabs}
\usepackage{needspace}
\usepackage{caption}
\usepackage{fancyhdr}
\usepackage{iftex}
\ifPDFTeX
  \usepackage[T1]{fontenc}
  \usepackage[utf8]{inputenc}
  \usepackage{textcomp} 
\else 
  \usepackage{unicode-math} 
  \defaultfontfeatures{Scale=MatchLowercase}
  \defaultfontfeatures[\rmfamily]{Ligatures=TeX,Scale=1}
\fi
\usepackage{lmodern}
\ifPDFTeX\else
\fi
\IfFileExists{upquote.sty}{\usepackage{upquote}}{}
\IfFileExists{microtype.sty}{
  \usepackage[]{microtype}
  \UseMicrotypeSet[protrusion]{basicmath} 
}{}
\makeatletter
\@ifundefined{KOMAClassName}{
  \IfFileExists{parskip.sty}{%
    \usepackage{parskip}
  }{
    \setlength{\parindent}{0pt}
    \setlength{\parskip}{6pt plus 2pt minus 1pt}}
}{
  \KOMAoptions{parskip=half}}
\makeatother
\usepackage{longtable,booktabs,array}
\usepackage{calc} 
\usepackage{etoolbox}
\makeatletter
\patchcmd\longtable{\par}{\if@noskipsec\mbox{}\fi\par}{}{}
\makeatother
\IfFileExists{footnotehyper.sty}{\usepackage{footnotehyper}}{\usepackage{footnote}}
\makesavenoteenv{longtable}
\usepackage{graphicx}
\makeatletter
\newsavebox\pandoc@box
\newcommand*\pandocbounded[1]{
  \sbox\pandoc@box{#1}%
  \Gscale@div\@tempa{\textheight}{\dimexpr\ht\pandoc@box+\dp\pandoc@box\relax}%
  \Gscale@div\@tempb{\linewidth}{\wd\pandoc@box}%
  \ifdim\@tempb\p@<\@tempa\p@\let\@tempa\@tempb\fi
  \ifdim\@tempa\p@<\p@\scalebox{\@tempa}{\usebox\pandoc@box}%
  \else\usebox{\pandoc@box}%
  \fi%
}
\fancypagestyle{plain}{
    \fancyhf{}
    \fancyhead[L]{Bartsch et al. (2026). Avatar-Mediated Personal Testimonials}
    \fancyhead[R]{\thepage}
    
}

\def\fps@figure{htbp}
\makeatother
\ifLuaTeX
  \usepackage{luacolor}
  \usepackage[soul]{lua-ul}
\else
  \usepackage{soul}
\fi
\usepackage{bookmark}
\IfFileExists{xurl.sty}{\usepackage{xurl}}{} 
\hypersetup{
  hidelinks,
  pdfcreator={LaTeX via pandoc}}

\usepackage{etoolbox}
\AtBeginEnvironment{thebibliography}{%
  \setlength{\itemindent}{-1.27cm}%
  \setlength{\leftmargin}{1.27cm}%
}

\title{Avatars as a Medium for Anonymized Sharing of Personal Testimonials. Perceived Authenticity, Empathy, and Prosocial Outcomes}

\author[1]{Anne Bartsch}
\author[1]{Simon M. Luebke}
\author[1]{Lea Teders}
\author[1]{Christal Bürgel}
\author[2]{Nils Hamann}
\author[2]{Gerik Scheuermann}
\author[2]{Richard Khulusi}

\affil[1]{Department of Communication and Media Studies, Leipzig University, Germany}
\affil[2]{Image and Signal Processing Group, Leipzig University; Center for Scalable Data Analytics and Artificial Intelligence (ScaDS.AI) Dresden/Leipzig, Leipzig University, Germany}
\date{}

\begin{document}

\maketitle

\vspace*{-28pt}
\begin{abstract}
\itshape
We explored the potential of avatars as an anonymized mode of
communication that combines naturalistic verbal and nonverbal expression
with a protective layer of identity. In a 2×2 between-subjects
experiment, participants viewed personal testimonials of individuals
with stigmatized experiences (sex work or homelessness). Personal
testimonials were presented either as video recordings of the original
human protagonists or by an AI avatar performing the same verbal and
nonverbal message. This allowed us to assess effects of avatar-mediated
testimonials compared to video-mediated testimonials on communication
outcomes. Avatars were rated lower on perceived authenticity and
empathy, but message acceptance and prosocial attitudes did not
significantly differ. However, avatar-mediated communication had
negative indirect effects on message acceptance and prosocial attitudes
via perceived authenticity and empathy. These effects were not moderated
by attitudes toward AI. Based on these findings, practical and ethical
implications for avatar-mediated communication and anonymization of
vulnerable protagonists are discussed.
\end{abstract}
\par\vspace{2pt}

\section{1 Introduction}

Personal testimonials are first-person narratives of individuals who
directly experienced specific circumstances or events (Cohen et al.,
2025; Watts, 2025). Such authentic voices play an important role in
interpersonal as well as public communication and tend to be associated
with favorable communication outcomes (Bartsch et al., 2026; Cohen et
al., 2025; Watts et al., 2025). For example, personal testimonials can
help reduce negative attitudes toward sexual minorities (Lu \& Li,
2025), persons with mental illness (Hecht et al., 2022; Lu et al.,
2026), and other stigmatized health conditions (Cohen et al., 2025). For
protagonists who share personal testimonials, however, such acts of
self-disclosure involve an inherent dilemma: Self-disclosure can provide
important benefits, including empathy, social support, trust, and
message acceptance (Andalibi, 2016; Hecht et al., 2022; Watts et al.,
2025; Uthappa, 2017). At the same time, self-disclosure entails
substantial risks of privacy violations and further stigmatization
(Andalibi, 2016; Kraemer et al., 2023; Krämer \& Schäwel, 2020).

In this paper, we aim to explore the potential of avatars as an
anonymized mode of communication that may be helpful for balancing the
risks and benefits of self-disclosure by combining key aspects of
authentic verbal and nonverbal expression with a ``protective layer of
identity'' (Xie et al., 2026, p. 2958). For example, avatars may
facilitate expression of individuals who would face social stigma, hate,
and retaliation if their identity were revealed, such as LGBTQ+
activists (Gramigna, 2024), persons with mental illness (Roth et al.,
2019), or survivors of sexualized violence (Khulusi et al., 2026).
Hearing such voices while protecting their identity is important in
public discourse (Gramigna, 2024). However, unresolved challenges
concerning data protection, media credibility, and audience perceptions
of avatars remain (Khulusi et al., 2026; Lin \& Latoschik, 2022; Maloney
et al., 2020; Weatherald, 2022).

To further examine avatars as medium for anonymous yet authentic
self-disclosure, we conducted an experiment in which participants viewed
personal testimonials of individuals with stigmatized experiences (sex
work or homelessness). In the video condition, participants saw a video
interview with the original human protagonists. In the avatar condition,
they saw an avatar performing the same verbal and nonverbal message.
Based on this 2×2 design, we examined the effects of avatar-mediated
communication compared to video-mediated communication on outcomes such
as perceived authenticity, empathy, message acceptance, and prosocial
attitudes toward stigmatized social groups represented in the interview.

\section{2 Effects of Avatar-Mediated
Self-Disclosure}\label{effects-of-avatar-mediated-self-disclosure}

\subsection{Perceived Authenticity of
Avatars}\label{perceived-authenticity-of-avatars}

Avatars are ``digital entities with anthropomorphic appearance,
controlled by a human or software, that are able to interact'' (Miao et al., 2022, p. 71). Technologies involved in avatar-mediated communication are rapidly evolving, including facial and full body representations, motion capture, facial expression tracking, image generation, facial and body animation, voice generation, and voice conversion (Lin \& Latoschik, 2022; Ouhnni et al., 2025; Rakesh et al., 2026). These technologies provide new affordances for anonymization, as they allow independent encoding and
simulation of a person's \emph{likeness} (their identifying facial,
vocal, and physical features) and their verbal and nonverbal
\emph{behavior} (Rakesh et al., 2026). Deepfakes provide an
example of how likeness and behavior can be independently encoded and
recombined for deceptive purposes (Pawelec, 2025), but
the affordances of avatar technologies can also be used in positive
ways, including privacy protection, role playing, exploration and
expression of identities (Freeman, 2024; Yang et al, 2026). Besides
entertainment-oriented uses like gaming (Banks \& Bowman, 2016) and
social virtual reality (Lin \& Latoschik, 2022), emerging applications
of avatars include therapy (Xie et
al., 2026) and education (Seufert et al., 2022).

With recent advances in AI-based image, video, and audio generation
technologies, avatars have become increasingly anthropomorphic, to the
point that audiences can barely distinguish avatars from video
recordings of human speakers (Lind, 2025). The uncanny valley hypothesis
(Mori et al., 2012) suggests that human-likeness is associated with
favorable perceptions, yet can turn uncanny if it approaches, but fails
to attain, a lifelike appearance. A recent meta-analysis
(Cihodaru-Ștefanache \& Podina, 2025) found that uncanny responses
occurred in some but not all studies, reflecting more complex patterns
of expectancy violations (e.g., a mismatch between form realism and
behavioral realism; Miao et al., 2022). As a general pattern, however,
greater human-likeness of avatars was associated with positive outcomes
such as perceived credibility, persuasiveness, and involvement
(Cihodaru-Ștefanache \& Podina, 2025; Nowak \& Fox, 2018). If viewers
were unaware that they were rating an avatar, perceptions did not
significantly differ from real human speakers (Lind, 2025). Yet,
substantial variation occurred in individual perceptions of avatars
depending on viewers' age, gender, education, personality, familiarity
with and attitudes toward avatar technologies (Cihodaru-Ștefanache \&
Podina, 2025; Lind, 2025).

Perceived authenticity has been identified as a key factor in
individuals' responses to avatars (Huang \& Jung, 2022; Koles et al.,
2024). Across different domains such as political communication (Lee
\&Yuan, 2025), marketing (Sahay et al., 2026), and health communication
(Roth et al., 2019), perceived authenticity of avatars emerged as a
significant predictor of message-consistent outcomes. This may seem
somewhat counterintuitive. How can authenticity -- the degree to which
actors appear to behave in congruence with their true self (Luebke \&
Engelmann, 2023; Wood et al., 2008) -- be attributed to avatars, when
the person represented by an avatar remains invisible, or when the
avatar represents a virtual character? Such attributions can be
explained by the computers are social actors (CASA) framework (Nass \&
Moon, 2000) which assumes that humans apply social rules and
expectations when interacting with digital technologies.

Drawing on the CASA framework, Huang and Jung (2022) proposed that users
tend to attribute (in)authenticity to avatars based on their consistency
with user expectations of agency and social identity. Ontologically,
such attributions are complex due to the multi-layered nature of
sources, messages, and interactions to which authenticity can be
attributed in avatar-mediated communication at the interface of fact and
fiction, human and machine agency (Huang \& Jung, 2022; Koles et al.,
2024; Lee, 2020). From a CASA perspective, however, such ontological
complexities do not seem to deter individuals from intuitively
attributing social categories such as authenticity to technological
artifacts and hybrid entities with combined human and machine agency
(Huang \& Jung, 2022).

Consistent with this reasoning, avatar research has replicated key
findings from research on perceived authenticity of influencers (Lee \&
Eastin, 2021), politicians (Luebke \& Engelmann, 2023), and protagonists
sharing personal testimonials (Nah, 2022). For example, perceived
authenticity of virtual influencers was associated with positive
attitudes (Um, 2023) and purchase intentions (Sahay et al., 2026);
perceived authenticity of a politician represented by an avatar
predicted voting intentions (Lee \& Yuan, 2025); and perceived
authenticity of an avatar-mediated testimonial was associated with
empathy and prosocial responses (Roth et al., 2019).

\Needspace{5\baselineskip}
Studies directly comparing the perceived authenticity of avatars with
conventional video recordings of human speakers are scarce and have
yielded mixed results. Roth et al. (2019) compared an avatar-mediated
testimonial of a person with alcohol use disorder with a video-mediated
testimonial and found that the avatar was perceived as more authentic
and elicited similar levels of empathy and prosocial responses. However,
the human video in their study was based on the performance of a lay
actor rather than an authentic first-person testimonial of a person
affected by the issue (Roth et al., 2019). Lee and Yuan (2025), by
contrast, found that an AI chatbot with an avatar representing a
politician was rated lower in perceived authenticity than a campaign
video of the same politician. Thus, the extent to which humans and
avatars communicating the same message differ in perceived authenticity
remains an open question. Therefore, we asked:

\emph{RQ1: Does avatar-mediated communication, compared to
video-mediated communication, have an effect on the perceived
authenticity of personal testimonials?}

\subsection{Attitudes Toward AI as a Moderator of the Perceived
Authenticity of
Avatars}\label{attitudes-toward-ai-as-a-moderator-of-the-perceived-authenticity-of-avatars}

To further explore individual differences in audience perceptions of
avatars, we considered a moderating influence of attitudes toward AI
(Schepman \& Rodway, 2023). With the controversies surrounding AI
technologies in mind, a recent line of research (Bauermann et al., 2025;
Huh et al., 2026) has begun to examine how individuals' perceptions of
avatars are shaped by their general attitudes toward AI. For example,
students with more positive attitudes toward AI reported greater
willingness to accept feedback from an avatar (Bauermann et al., 2025).
Moreover, in a study on AI news anchors, Huh et al. (2026) found that AI
anchors and the news they presented were rated less credible if they
were transparently labeled as AI generated, but this effect was
mitigated among participants with positive attitudes toward AI.

\Needspace{5\baselineskip}
With specific regard to perceived authenticity, research on the
moderating role of attitudes toward AI is only beginning to emerge. For
example, Kučinskas (2024) found that books and artwork were perceived to be
less authentic when labeled as AI generated and that this effect was
mitigated by trust in AI. Similarly, Sahay et al. (2026) found that,
compared to human influencers, AI-generated influencers were rated lower
on perceived authenticity and purchase intention and that this effect
was moderated by AI literacy. Therefore, we expected a moderating
influence of attitudes toward AI, such that positive effects of avatars
on perceived authenticity would be strengthened or negative effects
would be mitigated among participants with positive attitudes toward AI.

\emph{H1: If avatar-mediated communication has an effect on perceived
authenticity of personal testimonials, this effect will be positively
moderated by attitudes toward AI.}

\subsection{Perceived Authenticity of Personal Testimonials as a Pathway
to
Empathy}\label{perceived-authenticity-of-personal-testimonials-as-a-pathway-to-empathy}

Personal testimonials are defined by the fact that ``the story is told
by someone who directly experienced or witnessed the events as they
happened to themselves or to someone close'' (Cohen et al., 2025, p.
40). Such first-person narratives allow others to understand
protagonists' perspective and emotional experiences (Watts, 2025). These
qualities of personal testimonials are conceptually related to both
perceived authenticity and empathy.

Self-disclosure of personal experiences, intimacy, and emotional
immediacy emerged as key factors of perceived authenticity in social
media (Lee \& Eastin, 2021; Maares et al., 2021) and political
communication (Enli, 2015; Luebke \& Engelmann, 2023). These factors
were also correlated with further aspects of perceived authenticity such
as perceived sincerity, ordinariness, and consistency (Lee \& Eastin,
2021; Luebke \& Engelmann, 2023).

At the same time, first-person testimony and emotional self-disclosure
can facilitate empathy (Hecht et al., 2022; Watts et al., 2025). Empathy
has been characterized as a multifaceted concept which includes
\emph{cognitive empathy,} ``the ability to understand another's
feelings'' (Cuff et al., 2016, p. 147) and \emph{affective empathy,}
``the activation and experience of affective reactions to others'
experiences and/or expressions of emotions'' (Shen, 2010, p. 399).
Affective empathy further involves \emph{empathic concern,} ``an
other-oriented emotional response elicited by and congruent with the
perceived welfare of someone in need'' (Batson et al., 2015, p. 1),
which is associated with altruistic motivation and prosocial responses.
Research suggests that personal testimonials can elicit the full
spectrum of these empathic responses (Bartsch et al., 2026; Hecht et
al., 2022; Roth et al., 2019; Watts et al., 2025).

Despite their respective association with personal testimonials,
however, the causal relationship between perceived authenticity and
empathy has remained underexplored. We propose that perceived
authenticity may serve as a filter mechanism for avoiding emotional
manipulation by inauthentic empathy appeals. If empathy-eliciting
narratives are perceived as inauthentic, recipients may distance
themselves and refuse to engage emotionally. Without such a filter
mechanism, the altruistic and prosocial response tendencies associated
with empathy (Batson et al., 2015) would make individuals vulnerable to
manipulative uses of inauthentic stories. Eudaimonic narratives in
extremist propaganda (Frischlich, 2021) and empathy eliciting scam
messages (Distler et al., 2023) provide examples why critical assessment
of authenticity can be a healthy defense against emotional manipulation.

A somewhat different but theoretically related argument has been made by
Appel et al. (2019) who proposed that habitual attribution of
inauthenticity (e.g., corniness, manipulativeness) can serve as a
generalized defense against empathy-eliciting narratives among
individuals with personality disorders. A common assumption in both
arguments is that perceptions of inauthenticity can create psychological
distance and suppress empathic responses -- whether this defense is
situationally justified and healthy or overgeneralized and unhealthy.
Consistent with the idea that perceived authenticity serves as a filter
mechanism for empathy, Appel et al. (2019) found that perceived
inauthenticity was negatively correlated with empathic feelings. As a
positive counterpart of this relationship, Roth et al. (2019) observed
that perceived authenticity of personal testimonials was positively
correlated with affective and cognitive empathy. Therefore, we
hypothesize:

\emph{H2: Higher levels of perceived authenticity of personal
testimonials have a positive effect on empathy with the person
represented.}

The theoretical link between perceived authenticity and empathy assumed
in H2 further raises the question about possible indirect effects of
avatar-mediated communication on empathy. For example, if
avatar-mediated testimonials were perceived as less authentic, we would
expect that empathic responses should be diminished as well. Therefore,
we asked:

\emph{RQ2: Does avatar-mediated communication, compared to
video-mediated communication, have an indirect effect on empathy via
perceived authenticity?}

\subsection{Effects of Empathy on Message Acceptance and Prosocial
Attitudes}\label{effects-of-empathy-on-message-acceptance-and-prosocial-attitudes}

Empathy plays a key role in the processing and acceptance of narrative
messages in general (Shen, 2010) and of destigmatization messages in
particular (Hecht et al., 2022; Oliver et al., 2012). The
empathy-attitude model (Batson et al., 1997) suggests that empathy felt
toward a person from a stigmatized group can be transferred to other
members of that group, thereby reducing stigmatization of the group as a
whole. Studies on destigmatizing effects of empathy have found that
empathy with media characters can promote prosocial attitudes and
behavioral intentions -- for example, concerning persons with
experiences of homelessness (Bartsch \& Kloß, 2019), migration (Oliver
et al., 2012), mental illness (Hecht et al., 2022), and disabilities
(Bartsch et al., 2018). Such positive effects of empathy on
destigmatization have been replicated in the context of avatar-mediated
communication by Roth et al. (2019) who found that affective and
cognitive empathy were associated with prosocial intentions towards
persons with alcohol use disorder. Accordingly, we hypothesize:

\emph{H3: Higher levels of empathy in response to personal testimonials
have a positive effect on a) message acceptance and b) prosocial
attitudes toward the social group represented in the message.}

Taken together, the effects predicted in H2 and H3 suggest a mediation
model in which the perceived authenticity of personal testimonials has
indirect effects on message acceptance and prosocial attitudes via
empathy. We propose the mediation hypothesis:

\emph{H4: Higher levels of perceived authenticity have indirect effects
on a) message acceptance and b) prosocial attitudes via empathy.}

We further explored a serial mediation effect including a possible
influence of avatar- vs. video-mediated communication of personal
testimonials on perceived authenticity (RQ1) and empathy (RQ2) and
associated downstream effects on message acceptance (H3a/4a) and
prosocial attitudes (H3b/4b). Therefore, we pose the following research
question:

\emph{RQ3: Does avatar-mediated communication, compared to
video-mediated communication, have indirect effects on a) message
acceptance and b) prosocial attitudes via perceived authenticity and
empathy?}

Figure 1 provides a visual summary of the conceptual model implied in
our hypotheses and research questions.

\begin{figure*}[!t]
    \centering
    \includegraphics[width=\textwidth] {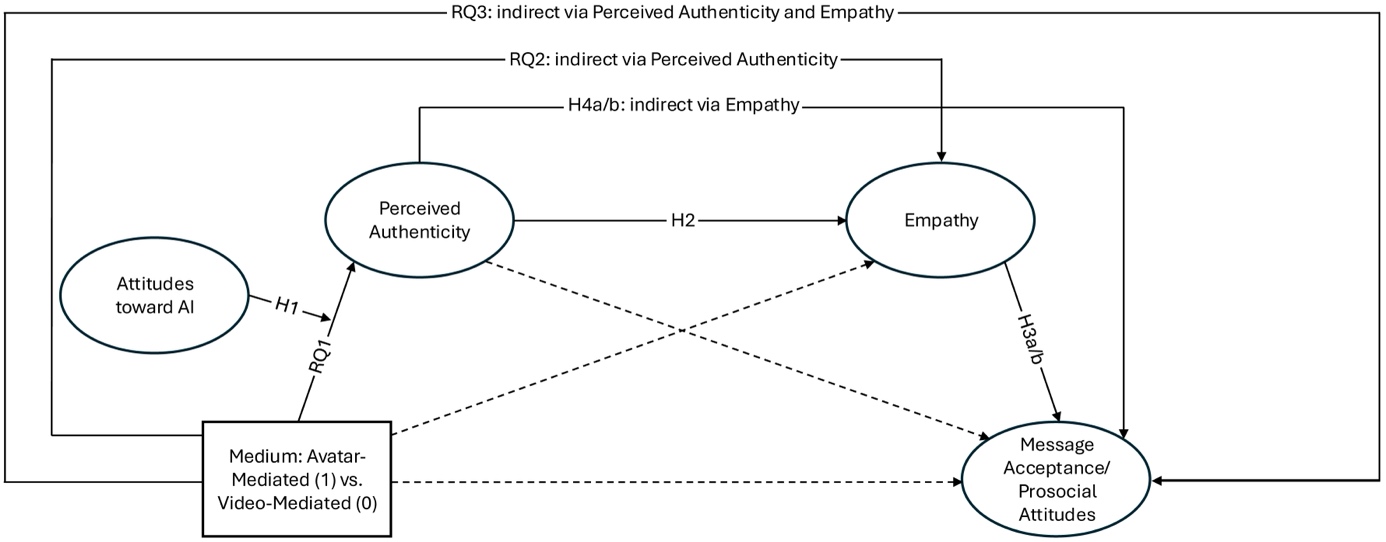}
    \captionsetup{justification=raggedright,singlelinecheck=false}
    \caption{Conceptual Model}
    \label{fig:conceptual-model}
    \begin{minipage}{\textwidth}
        \footnotesize
        \textit{Note.} This model integrates direct and indirect effects assumed in the hypotheses and research questions.
    \end{minipage}
\end{figure*}

\section{3 Method}\label{method}

\subsection{Design and Stimulus
Materials}\label{design-and-stimulus-materials}

To test the hypotheses and address the research questions (Figure 1), we
conducted a 2×2 between-subjects online experiment. Respondents viewed a
personal testimonial of an individual with experiences of either sex
work or homelessness (factor: topic) which was either presented by a
real person or an AI-generated avatar (factor: medium). The stimuli used
in the experiment were based on two publicly available videos from the
German interview format \emph{Frag ein Klischee} (Ask a Stereotype) in
which persons from stigmatized social groups respond to audience
questions (Hyperbole, 2021; 2022). Given the exploratory stage of our
research, we intentionally refrained from using personal testimonials of
vulnerable protagonists who wish to keep their identity private.
Instead, we used examples of personal testimonials from video interviews
which had been conducted by professional journalists and were already
published with the consent of protagonists. One protagonist was a woman
who had experienced forced sex work; the other was a man who had
experienced homelessness. The video-mediated stimuli were based on
excerpts of the original videos (sex work: 243 seconds; homelessness:
169 seconds). The video excerpts were normalized to reduce variations in
framing and scale of protagonists' faces to facilitate their use as a
motion reference for animating avatars.

In the avatar condition, the verbal and nonverbal message content was
identical to that of the video condition. The person interviewed was
represented by an avatar with similar appearance but without identifying
biometric information (see Figure 2). To create the avatar condition, we
used a software pipeline for video-driven avatar generation (Khulusi et
al., 2026), designed to (a) preserve verbal and nonverbal message
content of the original interview, (b) anonymize identifying biometric
information such as protagonists' face and voice, and (c) enable
reproducible and adaptable stimulus generation.

\begin{figure}[!ht]
    \centering
    \includegraphics[width=\columnwidth]{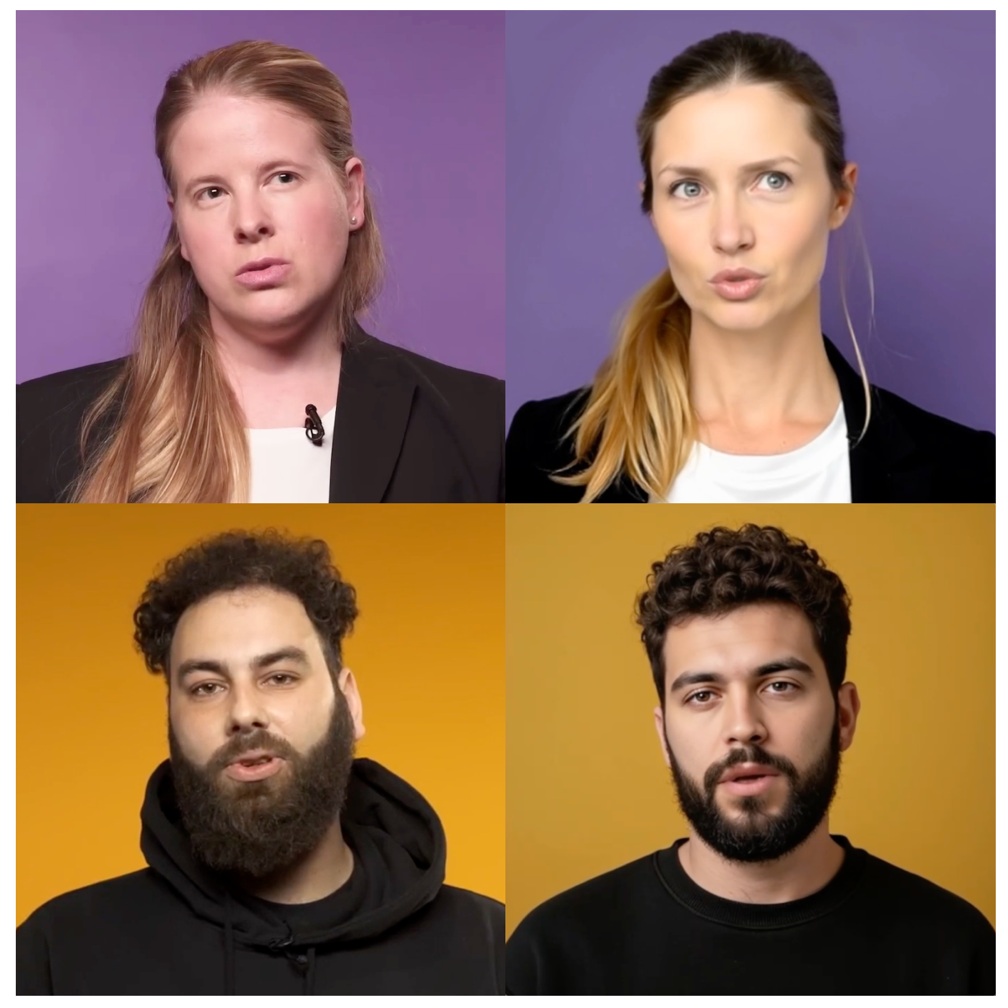}
    \captionsetup{justification=raggedright,singlelinecheck=false}
    \caption{Juxtaposition of Video-Mediated and Avatar-Mediated Testimonials}
    \label{fig:video-avatar}
    \vspace{6pt}
    \begin{minipage}{\columnwidth}
        \footnotesize
        \textit{Note.} Juxtaposition of single frames from the original interviews
        (left) and avatar-mediated versions (right). Nonverbal features like
        head, eye, and mouth movements were inferred from the original video.
    \end{minipage}
\end{figure}

The avatars were created using different tools to test alternative
animation methods. For the female avatar, we first generated a
non-identifiable portrait resembling the interviewee in general
appearance using Fooocus (Zhang, 2023). The portrait was animated with
minimal idle movements using SkyReel (SkyReels-AI, 2025). Then, the
normalized excerpts from the original video were used as a motion
reference to transfer the interviewee's facial expressions, head, eye,
and lip movements to the generated portrait using LivePortrait (Guo et
al., 2024), an implicit-keypoint-based portrait animation framework. For
the male avatar, the reference portrait was generated using FLUX.2
(Black Forest Labs, 2025) and animated directly, without the separate
idle-animation stage, using PersonaLive (Li et al., 2025), a
diffusion-based portrait-animation framework. Both avatar generation
pipelines resulted in avatar videos that reproduced the original video's
timing and key patterns of facial expressions with different
technological approaches, while masking the interviewee's identity.
Finally, for both avatars, the original voice recordings were converted
into anonymized synthetic voices using ElevenLabs. This procedure
preserved the linguistic content and overall prosodic characteristics of
the original recording while reducing the recognizability of the
speaker's voice.

Avatars were transparently labeled as such in the instructions for study
participants and were visually recognizable as avatars due to the beauty
bias of AI-generated images (Alvero et al., 2026) at the time of
creation and subtle artifacts such as noise in the hair, skin
pigmentation, and teeth. Respondents were randomly assigned to one of
the four stimulus conditions, asked to view the video, and to report
their perceptions and responses. The experimental design and data
collection were approved by the ethics committee of Leipzig University (Approval No.~2026.04.29\_eb\_396).

\subsection{Participants and
Procedure}\label{participants-and-procedure}

The online survey involved a convenience sample of German-speaking
volunteers recruited via social media. Based on a priori power analysis
(statistical power 1--$\beta$ = .90, significance level $\alpha$ = .05, medium effect
size f = 0.25), our planned total N was ≥ 171. After data cleaning (see,
\href{https://osf.io/4s7p9/overview?view_only=83fd79df6a0a476ba3d5498348db7a90}{Supplementary
Materials on OSF}), the final sample consisted of 215 respondents (age:
\emph{M} = 36.0, \emph{SD} = 16.7, range = 18-78; 67.4\% female; 86.0\%
higher education). The four stimulus variants were embedded in an online
questionnaire, which started with an informed consent page and a test
video. Before viewing the stimulus video, participants in both
conditions were asked to report their attitudes toward AI. Then, the
topic and the person in the video were introduced, including content
warnings on sensitive topics like sexualized violence and homelessness.
To ensure transparent and ethical use of AI, the avatar condition also
included a statement that the person's appearance and voice had been
altered using an AI avatar to anonymize protagonists. The introduction
for the original video was identical, except for the statement on
anonymization. After viewing the video, respondents were asked to rate
the perceived authenticity of the protagonist, their empathy with the
protagonist, their message acceptance, and their general attitudes
toward persons with experiences of sex work or homelessness
respectively. At the end of the survey, they completed demographic
measures. Finally, participants were thanked and debriefed, including a
link to the original video as well as links to information websites
about the topic.

\subsection{Measures}\label{measures}

For all scales in the study, measurement models were tested in R Version
4.6.1 using the lavaan package (Rosseel, 2012). An overview of the
measurement models and their model fit is provided in the
\href{https://osf.io/4s7p9/overview?view_only=83fd79df6a0a476ba3d5498348db7a90}{Supplemental
Materials (SM2)}.

\emph{Attitudes toward AI.} General attitudes toward AI were assessed
using a short version of the Attitude toward AI Technologies
scale (Schepman \& Rodway, 2023). We selected four items of the
scale, two positive items (e.g., ``AI is exciting'') and two negative
items (e.g., ``I think, AI is dangerous'') (1 = strongly disagree, 7 =
strongly agree, negative items reverse scored, \emph{M} = 4.40,
\emph{SD} = 1.00; $\alpha$ = .72). To account for shared variance caused by the negative wording of two items, we included an additional method factor in the model. 

\emph{Perceived authenticity.} Measures of perceived authenticity
typically overlap with perceived credibility (Nah, 2022; Ohanian, 1990).
Therefore, we included a set of seven semantic differentials covering
both to analyze their factor structure. The measurement model yielded
two factors, the first of which could be interpreted as credibility (5
items: credible/not credible, honest/dishonest, reliable/unreliable,
sincere/insincere, trustworthy/untrustworthy) and the second as
authenticity (2 items: authentic/inauthentic, genuine/not genuine). We
therefore decided to use only the second factor with two items (1 =
``inauthentic'', 7 = ``authentic and 1 = ``not genuine'', 7 =
``genuine'', \emph{M} = 4.85, \emph{SD} = 1.86; $\alpha$ = .90).

\emph{Empathy.} Two scales were combined to measure empathy as a latent
second-order factor. First, we measured affective empathy using five
items (Batson et al., 1997; Hecht et al., 2022): ``moved,'' ``tender,''
``poignant,'' ``emotional,'' ``compassionate'' (1 = not at all; 7 = very
much, \emph{M} = 4.35, \emph{SD} = 1.42, $\alpha$ = .94). Second, we measured
cognitive empathy using the scale by Shen (2010), including the item ``I can see {[}protagonist{]}'s point of view'' (1 =
not at all, 7 = completely, \emph{M} = 5.47, \emph{SD} = 1.03, $\alpha$ = .80).

\emph{Message acceptance.} We measured respondents' message acceptance with a three-item scale (Shen, 2010) including items such as ``I agree
with the position advocated by {[}protagonist{]}'' (1 = strongly
disagree, 7 = strongly agree, \emph{M} = 5.93, \emph{SD} = 1.04, $\alpha$ =
.92).

\emph{Prosocial attitudes.} Attitudes toward stigmatized groups (persons
with experiences of sex work / homelessness) were measured using adapted
versions of the scale by Batson et al. (1997), which comprises five
items and has previously been used in destigmatization research (e.g.,
Hecht et al., 2022). The measurement model indicated that, in our study,
four items loaded onto two attitude components: personal relevance
(e.g., ``How much do you personally care about the plight of sex workers
/ homeless people,'' 1 = not important at all, 7 = very important,
\emph{M} = 4.69, \emph{SD} = 1.14, $\alpha$ = .67) and societal relevance
(e.g., ``Our society should do more to protect the welfare of sex
workers / homeless people,'' 1 = strongly disagree, 7 = strongly agree,
\emph{M} = 5.59, \emph{SD} = 1.21, $\alpha$ = .86). The fifth item (``In
general, what are your feelings toward sex workers / homeless people?''
1 = very negative, 7 = very positive, \emph{M} = 4.16, \emph{SD} = 1.17)
could not be assigned and was retained as a single
indicator.

Supplemental materials including the questionnaire, data, data cleaning,
measurement models, and analysis scripts are available at:
\url{https://osf.io/4s7p9/overview?view_only=83fd79df6a0a476ba3d5498348db7a90}

\subsection{Analysis}\label{analysis}

To test our hypotheses and answer our research questions, we estimated
structural equation models (SEM) in R using the lavaan package (Rosseel,
2012). Perceived authenticity, attitudes toward AI, empathy, message
acceptance, and prosocial attitudes were each modeled as latent
variables. To reduce the complexity of the model and test the robustness
of findings for different dependent variables, we estimated separate
models for message acceptance (SEM1) and prosocial attitudes (SEM2). To
compute a latent interaction between the experimental factor
(avatar-mediated vs. video-mediated testimonial) and attitudes toward
AI, we calculated a third model (SEM3) using the modsem package
(Slupphaug et al., 2025). The significance of the direct, indirect, and
total effects was assessed using 5,000 bootstrap samples and based on
the bias-corrected and accelerated confidence intervals (Hayes, 2009).
All three models showed an acceptable fit to the data (message
acceptance: $\chi^2$ = 206.444 (83), \emph{p} \textless{}
.001, CFI = .95, RMSEA = .09, SRMR = .08; prosocial attitudes: $\chi^2$  = 221.033 (110), \emph{p} \textless{} .001, CFI =
.95, RMSEA = .07, SRMR = .07; latent interaction model:
$\chi^2$ = 441.377 (218), \emph{p} \textless{} .001, CFI =
.92, RMSEA = .07, SRMR = .07).

\begin{table*}[!t]

\refstepcounter{table}
\label{tab:anova}

\noindent\textbf{Table \thetable}\\
\noindent\textit{ANOVA with Main and Interaction Effects of the Experimental Conditions on the DVs}
\centering
\begin{tabularx}{\textwidth}{
    >{\raggedright\arraybackslash}p{0.20\textwidth}
    >{\raggedright\arraybackslash}X
    c c c c
}
\toprule
\textbf{Dependent Variables} &
\textbf{Experimental Factors} &
\textit{\textbf{df}} &
\textit{\textbf{F}} &
\textit{\textbf{p}} &
\textit{\textbf{$\eta^2$}} \\
\midrule

Authenticity\textsuperscript{A} & Medium (avatar vs. video) & 1 & 99.35 & $< .001$ & .320 \\
& Topic (sex work vs. homeless) & 1 & 2.33 & .13 & .011 \\
& Medium $\times$ Topic & 1 & 14.20 & $< .001$ & .063 \\
& error & 211 & & & \\

Empathy & Medium (avatar vs. video) & 1 & 14.46 & $< .001$ & .064 \\
& Topic (sex work vs. homeless) & 1 & 2.43 & .12 & .011 \\
& Medium $\times$ Topic & 1 & 0.77 & .38 & .004 \\
& error & 211 & & & \\

Message acceptance & Medium (avatar vs. video) & 1 & 0.04 & .85 & $< .001$ \\
& Topic (sex work vs. homeless) & 1 & 2.58 & .11 & .012 \\
& Medium $\times$ Topic & 1 & 0.13 & .72 & $< .001$ \\
& error & 208 & & & \\

Prosocial attitudes & Medium (avatar vs. video) & 1 & 0.36 & .55 & .002 \\
& Topic (sex work vs. homeless) & 1 & 2.84 & .09 & .013 \\
& Medium $\times$ Topic & 1 & 1.37 & .24 & .006 \\
& error & 211 & & & \\

\bottomrule
\end{tabularx}
\vspace{4pt}
\begin{flushleft}
\footnotesize
Note. \textsuperscript{A}The main effect of medium on authenticity was also present in a model without an interaction effect between medium and topic ($F(1, 212) = 93.53$, $p < .001$, $\eta^2 = .306$).
\end{flushleft}

\end{table*}

\section{4 Results}\label{results}

\subsection{\texorpdfstring{Preliminary Analyses
}{Preliminary Analyses }}\label{preliminary-analyses}

Main and interaction effects of the stimulus conditions on the dependent
variables were first tested by conducting a 2 (avatar-mediated vs.
video-mediated) x 2 (topic: sex work vs. homelessness) univariate
analysis of variance (see Table 1).

We found a significant negative effect of the medium on perceived
authenticity (\emph{F}(1, 211) = 99.35, \emph{p} \textless{} .001) and
empathy (\emph{F}(1, 211) = 14.46, \emph{p} \textless{} .001),
indicating that the avatar-mediated testimonials were perceived as less
authentic (\emph{M\textsubscript{avatar}} = 3.80,
\emph{SD\textsubscript{avatar}} = 1.71; \emph{M\textsubscript{video}} =
5.87, \emph{SD\textsubscript{video}} = 1.36) and elicited less empathy
(\emph{M\textsubscript{avatar}} = 4.55, \emph{SD\textsubscript{avatar}}
= 1.06; \emph{M\textsubscript{video}} = 5.13,
\emph{SD\textsubscript{video}} = 1.05) than the original video-mediated
testimonials. Main effects of the medium on message acceptance and
prosocial attitudes were not significant. There were no main effects of
the topic on any of the variables. A significant interaction effect of
medium and topic on perceived authenticity (\emph{F}(1, 211) = 14.20,
\emph{p} \textless{} .001) emerged: The negative effect of avatars on
perceived authenticity was stronger for the topic of sex work than for
homelessness (Sex work: \emph{M\textsubscript{avatar}} = 3.52,
\emph{SD\textsubscript{avatar}} = 1.65; \emph{M\textsubscript{video}} =
6.37, \emph{SD\textsubscript{video}} = 0.74; Homelessness:
\emph{M\textsubscript{avatar}} = 4.00, \emph{SD\textsubscript{avatar}} =
1.74; \emph{M\textsubscript{video}} = 5.30,
\emph{SD\textsubscript{video}} = 1.65). However, the effect of
avatar-mediated communication on perceived authenticity was negative and
significant for both topics and no interaction effects on other
variables emerged. Therefore, we concluded that the general pattern of
effects was consistent for both topics and that the two topic conditions
could be merged for further analyses focusing on the effects of the
medium condition.

\subsection{\texorpdfstring{Main Analyses
}{Main Analyses }}\label{main-analyses}

\begin{figure*}[!t]
    \centering
    \includegraphics[width=\textwidth] {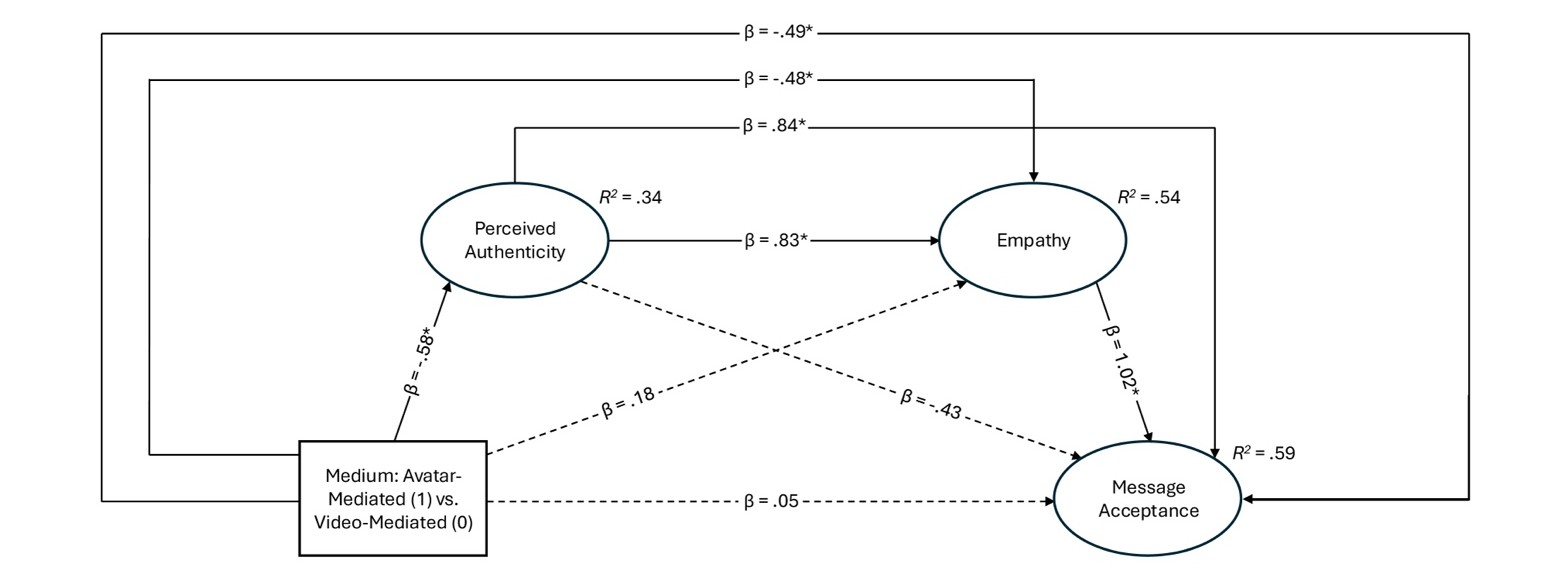}
    \captionsetup{justification=raggedright,singlelinecheck=false}
    \caption{Structural Equation Models (SEM1) with Message Acceptance as Dependent Variable}
    \label{fig:sem3}
    \begin{minipage}{\textwidth}
        \footnotesize
        \textit{Note.} SEM with standardized coefficients. The significance of the direct, indirect, and total effects was assessed using 5,000 bootstrap samples. The effects were considered significant (*) when the bias-corrected and accelerated CIs did not include the value of 0.
    \end{minipage}
\end{figure*}

Our first research question asked about the effect of avatar-mediated
vs. video-mediated testimonials on perceived authenticity. Consistent
with the ANOVA results, the structural equation model (SEM1) showed a
significant negative effect of the avatar condition on perceived
authenticity ($\beta$ = -.58, SE = 0.06, 95\% BCa CI {[}-0.68, -0.46{]}),
indicating that both avatars were perceived as less authentic than the
original videos of the human protagonists. The full model, including the
obtained estimates, is depicted in Figure 3.

\Needspace{8\baselineskip}
Hypothesis 1 proposed that the effect of avatar-mediated communication
on perceived authenticity would be moderated by participants' attitudes
toward AI. The structural equation model (SEM3) showed no significant
effect of the latent interaction between the avatar condition and
attitudes toward AI on perceived authenticity ($\beta$ = 0.02, SE = 0.07, 95\%
BCa CI {[}-0.13, 0.15{]}). This indicates that the effect of avatars on
perceived authenticity did not depend on respondents' attitudes toward
AI, meaning that H1 was not supported.

In Hypothesis 2, we proposed an effect of perceived authenticity on
empathy toward the person represented in the video. As expected, SEM1
yielded a significant positive effect of perceived authenticity on
empathy with protagonists ($\beta$ = .83, SE = 0.10, 95\% BCa CI {[}0.61,
0.99{]}). The more the protagonists' testimonials were perceived as
authentic, the more pronounced were participants' reported responses of
affective and cognitive empathy with protagonists. H2 was thus
supported.

\begin{figure*}[!t]
    \centering
    \includegraphics[width=\textwidth] {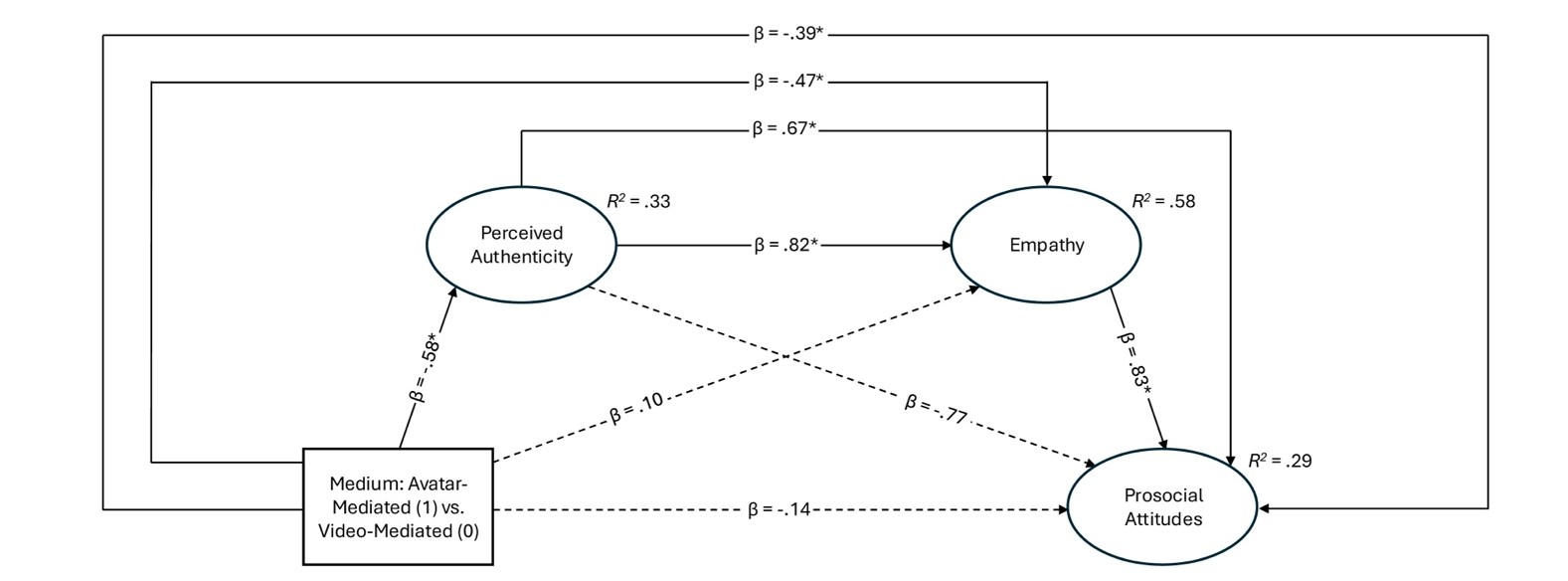}
    \captionsetup{justification=raggedright,singlelinecheck=false}
    \caption{Structural Equation Model (SEM2) with Prosocial Attitudes as Dependent Variablee}
    \label{fig:sem4}
    \begin{minipage}{\textwidth}
        \footnotesize
        \textit{Note.} SEM with standardized coefficients. The significance of the direct, indirect, and total effects was assessed using 5,000 bootstrap samples. The effects were considered significant (*) when the bias-corrected and accelerated CIs did not include the value of 0.
    \end{minipage}
\end{figure*}

RQ2 asked whether avatar-mediated communication, compared to
video-mediated communication, has an indirect effect on empathy via
perceived authenticity. We found a negative indirect effect of the
avatar condition via perceived authenticity on empathy ($\beta$ = -.48, SE =
0.08, 95\% BCa CI {[}-0.64, -0.34{]}), indicating that lower empathy
toward avatars compared to the original video was mediated by lower
perceived authenticity. Consistent with the ANOVA results, the
corresponding total effects of avatars on empathy (SEM1: $\beta$ = -.30, SE =
0.09, 95\% BCa CI {[}-0.49, -0.09{]}) was significant as well.

In Hypotheses 3a and 3b, we proposed effects of perceived empathy on
message acceptance and on prosocial attitudes toward the stigmatized
groups represented by protagonists. The structural equation models
showed, in each case, a positive effect of empathy on message acceptance
(SEM1: $\beta$ = 1.02, \emph{SE} = 0.37, 95\% BCa CI {[}0.63, 1.78{]}) and on
prosocial attitudes (SEM2: $\beta$ = .83, \emph{SE} = 0.43, 95\% BCa CI
{[}0.24, 1.74{]}). Accordingly, empathy toward protagonists positively
influenced acceptance of their messages and general attitudes toward the
social groups of persons with similar stigmatized experiences (i.e., sex
work or homelessness). H3a and H3b were thus supported.

Hypotheses 4a and 4b assumed that empathy would mediate the effects of
perceived authenticity on message acceptance and prosocial attitudes.
Our analysis revealed a significant indirect effect of perceived
authenticity via empathy on message acceptance ($\beta$ = .84, \emph{SE} =
0.41, 95\% BCa CI {[}0.46, 1.77{]}) and on prosocial attitudes ($\beta$ = .67,
\emph{SE} = 0.44, 95\% BCa CI {[}0.19, 1.65{]}). Thus, higher levels of
perceived authenticity led to greater empathy, which in turn increased
message acceptance and reinforced prosocial attitudes. Thus, H4a and H4b
were supported.

Finally, RQ3 asked whether avatar-mediated communication would
indirectly affect message acceptance and prosocial attitudes through a
serial mediation via perceived authenticity and empathy. SEM1 showed a
significant serial indirect effect of avatars on message acceptance via
perceived authenticity and empathy ($\beta$ = -.49, \emph{SE} = 0.25, 95\% BCa
CI {[}-1.07, -0.26{]}). Consistent with the ANOVA results, however, we
found no significant direct effect of avatars on message acceptance ($\beta$ =
.05, \emph{SE} = 0.13, 95\% BCa CI {[}-0.19, 0.25{]}) nor a significant
total effect ($\beta$ = -.006, \emph{SE} = 0.07, 95\% BCa CI {[}-0.15,
0.13{]}). 
We also found a significant serial indirect effect of avatars on
prosocial attitudes via perceived authenticity and empathy ($\beta$ = -.39,
\emph{SE} = 0.26, 95\% BCa CI {[}-1.01, -0.11{]}). Again, the
corresponding direct effect ($\beta$ = -.14, \emph{SE} = 0.14, 95\% BCa CI
{[}-0.47, 0.08{]}) and total effect ($\beta$ = -.005, \emph{SE} = 0.09, 95\%
BCa CI {[}-0.19, 0.16{]}) were not significant. As explained in the
discussion section, the absence of significant direct and total effects
does not undermine the validity of significant indirect effects (Hayes,
2022), but it may indicate a confounding influence of other unobserved
mediating variables. The full model with prosocial attitudes as
dependent variable, including the obtained estimates, is depicted in
Figure 4.

\section{5 Discussion}\label{discussion}

We aimed to examine how anonymized sharing personal testimonials through
avatars may influence audience perceptions of authenticity and related
communication outcomes such as empathy, message acceptance, and
prosocial attitudes. To this end, we conducted an online experiment in
which respondents viewed personal testimonials of individuals with
stigmatized experiences (sex work or homelessness) that were
presented in the form of either original video recordings of the
protagonists or avatars performing the same verbal and nonverbal
message.

Our findings indicate that, across both topics, avatar-mediated
testimonials were perceived as less authentic (RQ1) and elicited less
empathy (RQ2) than the original video-mediated testimonials used as a
comparison condition. Other than expected in H1, however, differences in
perceived authenticity of avatars were not moderated by general
attitudes toward AI. Moreover, total effects of avatars on message
acceptance and prosocial attitudes were not significant. This might
indicate that, although avatar-mediated communication took a toll on
perceived authenticity and empathy, message consistent communication outcomes were not
adversely affected. However, a more fine-grained picture emerged in
terms of indirect effects. As expected, lesser perceived authenticity
was associated with lower empathic responses (H2), which in turn
detracted from message acceptance and prosocial attitudes (H3),
resulting in a negative indirect effect of perceived authenticity on
these communication outcomes (H4). Combined with a negative effect of
avatars on perceived authenticity, this led to negative indirect effects
of avatars on message acceptance and prosocial attitudes (RQ3). These
negative indirect effects indicate that perceptions of low authenticity
were consequential and detracted from message-consistent outcomes, at
least for some participants. This pattern of results has theoretical as
well as practical implications.

\subsection{Perceived Authenticity as a Predictor of Empathic and
Prosocial
Responses}\label{perceived-authenticity-as-a-predictor-of-empathic-and-prosocial-responses}

In terms of theoretical implications, the relationship of perceived
authenticity and empathy with prosocial communication outcomes assumed
in H2-4 was supported, consistent with the exploratory path model of
Roth et al. (2019). In both studies, perceived authenticity of
avatar-mediated testimonials served as a key predictor of empathic and
prosocial responses. Interestingly, this pattern of results remained
consistent although the effect of avatars on perceived authenticity was
reversed in our study. Avatars were rated less authentic, rather than
more authentic, as in the study of Roth et al. (2019). This may
be explained by different comparison conditions. In our study,
testimonials were presented by real protagonists affected by the issue,
whereas Roth et al. (2019) used a testimonial performed by a lay actor.
Thus, relative perceptions of avatar authenticity may differ depending
on comparison conditions, but the effects of perceived authenticity on
empathy and prosocial responses remained consistent.

This pattern of effects seems worthwhile to examine further, not only in
the context of avatar-mediated communication, but for other forms of
mediated testimonials as well. For example, Hecht et al. (2022) found
that personal testimonials of individuals with mental illness elicited
higher levels of empathy and prosocial responses when they were framed
as actual testimonials of persons affected vs. enacted fictional
portrayals. Perceived authenticity likely contributed to this effect but
was not measured in their study. Integrating research on perceived
authenticity (Lee \& Eastin, 2021; Luebke \& Engelmann, 2023) and
personal testimonials (Bartsch et al., 2026; Cohen et al., 2025; Hecht
et al., 2022; Watts et al., 2025) would be fruitful for both lines of
research. For example, determinants of perceived authenticity observed
in other domains like social media (Lee \& Eastin, 2021) and political
communication (Luebke \& Engelmann, 2023) included perceived
ordinariness, consistency, immediacy, and emotional intimacy. Such
authenticity factors could be applied to personal testimonials and be
complemented with testimonial-specific factors to examine their effects
on empathy and prosocial responses.

\subsection{Antecedents of Perceived
Authenticity}\label{antecedents-of-perceived-authenticity}

With the effects of perceived authenticity on empathy and prosocial
responses in mind, it seems important to better understand how
perceptions of authenticity are formed in general, and in the case of
avatars in particular. An avatar-specific factor examined in our study
was participants' attitudes toward AI. We expected an interaction
effect, such that avatar-mediated testimonials would be perceived as
less authentic among participants with negative attitudes toward AI.
Although similar interaction effects have been observed in other studies
(e.g., Kučinskas, 2024; Sahay et al., 2026), no significant interaction
occurred in our study. A possible explanation is that the influence of
attitudes toward AI may be context specific. In our study, avatars were
introduced not as a source of AI-generated messages but as an anonymized
mode of communication for personal testimonials shared by human
protagonists. Thus, it seems plausible that ethical justification of AI
use (Arango et al., 2023) and perception of human agency behind avatars
(Huang \& Jung, 2022; Nowak \& Fox, 2018) might have partly offset the
influence of negative attitudes toward AI. Further research is needed to
follow up this finding.

If negative attitudes toward AI did not play a significant role, what
else might have detracted from the perceived authenticity of
avatar-mediated testimonials compared to video-mediated testimonials?
Integrating research on avatar perception (Cihodaru-Ștefanache \&
Podina, 2025; Huang \& Jung, 2022; Nowak \& Fox, 2018) with research on
factors of perceived authenticity such as ordinariness, immediacy, and
consistency (Lee \& Eastin, 2021; Luebke \& Engelmann, 2023) might offer
directions for further research. For example, form anthropomorphism
(e.g., realistic vs. exaggerated attractiveness) may predict perceived
ordinariness. Behavioral anthropomorphism (e.g., naturalistic vs.
robotic nonverbal expression) may predict perceived emotional immediacy.
And attribution of agency (human-authored vs. AI-generated message) may
predict perceived consistency.

A possible inauthentic feature of the avatars in our study was the
beauty bias of AI-generated images (Alvero et al., 2026), which might
have detracted from perceived ordinariness of the avatars and might thus
have undermined their perceived authenticity. As an alternative
approach, data donations of human volunteers could be used to replace
protagonists' faces and voices (Gramigna, 2024). Another possible source
of perceived inauthenticity were subtle artifacts in the video-driven
animation of features such as hair, skin, and teeth. Such artifacts
might have reminded participants of the artificial nature of the
avatars. Further research is needed to follow up effects of
avatar-specific factors on perceived authenticity and to update findings
as avatar technologies evolve.

\subsection{Practical and Ethical
Implications}\label{practical-and-ethical-implications}

In terms of practical and ethical implications, our study yielded mixed
results. Like in the study of Roth et al., (2019), the overall effect of
avatars on communication outcomes such as message acceptance and
prosocial attitudes was neutral. When considered in isolation, this
finding might suggest that avatar technologies are advanced enough to
anonymize vulnerable protagonists without compromising prosocial communication
outcomes. However, the negative effects of avatars on perceived
authenticity and empathy and resulting indirect effects on message
acceptance and prosocial attitudes suggest that avatars need to be used
with caution until their perception and effects are sufficiently
well-researched.

In the field of journalism, avatars have been discussed as a promising
yet controversial medium for source anonymization (Gramigna, 2024;
Weatherald, 2022). For example, video journalists voiced concerns about
data protection and media credibility when using digital technologies
for source anonymization (Weatherald, 2022). Further research on
audience perceptions of avatars is needed before they can be recommended
as an anonymous yet authentic medium for protecting vulnerable
protagonists. Moreover, data protection issues associated with
avatar-mediated communication (Lin \& Latoschik, 2022; Maloney et al.,
2020) need to be addressed. The software pipelines used for stimulus
creation in our study were mostly based on open-source tools (e.g., Guo
et al., 2024; Li et al., 2025; Zhang, 2023), but further research, specifically in the domain of open-source voice conversion 
(e.g., AI Hispano, 2023), is needed
to provide independent and user-controlled tools for avatar creation
that can be locally hosted and operated in accord with data protection
requirements (Khulusi et al., 2026).

\subsection{Limitations}\label{limitations}

Our findings need to be interpreted with several methodological
limitations in mind. The stimulus set of personal testimonials was
small, including one male and one female protagonist speaking about
different topics and two avatars created with different software tools.
Avatar effects were largely comparable between topics and tools, but
subtle differences occurred, such as a smaller decrease of perceived
authenticity for the avatar representing the male protagonist who had
experienced homelessness. Such differences are difficult to interpret as
it remained unclear whether they were attributable to protagonists'
gender, topic, message content, software tools, or other avatar-specific
factors. Research using larger stimulus sets would allow for more
fine-grained analyses.

Further limitations concern the predominantly female and well-educated
convenience sample as well as the measurement of perceived authenticity
and prosocial responses. Measures of perceived authenticity in research
on personal testimonials and avatars are under-developed and tend to
overlap with perceived credibility (Nah, 2022; Ohanian, 1990). Our
measurement model yielded an authenticity factor with only two items.
More sophisticated measures of perceived authenticity exist for
politicians (Luebke \& Engelmann, 2023) and influencers (Lee \& Eastin,
2021), but these measures were designed for strategic communicators and
may not be readily transferable to protagonists who share personal
testimonials. Moreover, avatar-specific aspects of perceived
authenticity remain to be explored and operationalized. Roth et al.
(2019) used a single item, ``authentic,'' which was also one of the two
items in our study. This item was highly correlated with more
fine-grained measures of perceived authenticity in political
communication (Luebke \& Engelmann, 2023), which underscores its
validity. Nevertheless, it would be worthwhile to refine measurement of
perceived authenticity with a special focus on personal testimonials and
avatars.

Prosocial attitudes were measured with the scale of Batson et al. (1997)
which has been used in numerous studies on empathy and destigmatization.
However, our initial measurement model revealed a poor fit, probably due
to methodological artifacts, because this measure uses different
response scales for different groups of items. We fixed this by modeling
prosocial responses as a higher order factor with sub-factors for items
sharing the same response scales, but results need to be interpreted
with this measurement issue in mind.

The discrepancy between significant indirect effects and nonsignificant
total effects of avatars on communication outcomes further raises the
question about possible unobserved variables that might have cancelled
out the indirect effects assumed in the theoretical model (Hayes, 2022).
For example, while the use of avatars lowered perceived authenticity, it
might also have increased the salience of protagonists' emotional
vulnerability, or aroused participants' curiosity about the message --
which might have compensated for lower perceived authenticity. Further
research is needed to disentangle perceived authenticity and empathy
from other possible mediators of avatar effects on communication
outcomes.

\subsection{Conclusion and Outlook}\label{conclusion-and-outlook}

With these open practical, ethical, and methodological questions in
mind, we hope that our study may stimulate further research on the
perceived authenticity of avatars. Avatar-mediated communication has
long been limited to gaming and social VR platforms (Banks \& Bowman,
2016; Maloney et al., 2020) but is becoming increasingly common on
social media (Huang \& Gu, 2026). In journalism, avatars are still a
niche phenomenon (Gramigna, 2024), but voice-to-voice conversion -- one of the technologies used in our study --
has recently become a standard solution for source anonymization.

Scientific exploration of these emerging technologies and communication
practices seems important at a time when avatar-mediated testimonials
are already present in social media and may soon enter the mainstream
(Freeman et al., 2024; Huang \& Gu, 2026; Wu, 2025).

Concerning the potential of avatars as an anonymous yet authentic medium
for sharing personal testimonials on stigmatized experiences, our
findings are mixed and preliminary, meaning that we cannot currently
recommend such an approach for practical application with vulnerable
protagonists. We intentionally used testimonials that were already
published with the consent of protagonists. Whether avatars can be
useful as a protected mode of communication for vulnerable protagonists
who wish to keep their identity private cannot be determined from the
perspective of audience research alone. Further research is needed that
integrates audience perceptions with the perspectives of protagonists
who share personal experiences through avatars (Freeman et al., 2024;
Huang \& Gu, 2026; Wu, 2025), media professionals who work with
anonymized testimonials (Weatherald, 2022), and computer experts
involved in the development of avatar technologies (Khulusi et al.,
2026; Roth et al., 2019). We
hope that our findings will stimulate further integration of these
emerging lines of research.

\textbf{Data Availability}

The data underlying this article are available at OSF:
\url{https://osf.io/4s7p9/overview?view_only=83fd79df6a0a476ba3d5498348db7a90}

\textbf{AI Disclosure Statement}

The authors acknowledge using generative AI tools to create stimulus
materials for the avatar condition. Fooocus and FLUX.2 were used to
generate still images of the avatars. SkyReels was used for idle
animation. LivePortrait and PersonaLive were used for video-driven
animation of the avatars with the original videos as motion reference.
ElevenLabs was used for voice conversion of the original voice
recordings. During the preparation of this work, no other AI tools were
used.

\section{\texorpdfstring{\hfill\break
References}{ References}}\label{references}

\noindent\hangindent=0.5cm\hangafter=1
AI Hispano (2023). Applio: Open source, free AI voice conversion tool. Github. \url{https://github.com/iahispano/Applio}

\noindent\hangindent=0.5cm\hangafter=1
Alvero, A., Dennison, D. V., Crespin, A., Kim, H., Regla-Vargas, A.,
Akerkar, A., McNealy, J., \& Kizilcec, R. (2026). Generative AI produces
and transmits beauty bias (Version 1). arXiv.
\url{https://doi.org/10.48550/ARXIV.2610.22553}

\noindent
\parbox{\columnwidth}{%
\hangindent=0.5cm
\hangafter=1
Andalibi, N. (2016). Social Media for Sensitive Disclosures and Social
Support. \textit{Proceedings of the 19th International Conference on Supporting
Group Work} (pp.~461--465). ACM.
\url{https://doi.org/10.1145/2957276.2997019}}

\noindent
\parbox{\columnwidth}{%
\hangindent=0.5cm
\hangafter=1
Appel, M., Slater, M. D., \& Oliver, M. B. (2019). Repelled by virtue?
The dark triad and eudaimonic narratives. \emph{Media Psychology},
\emph{22}(5), 769--794.
\url{https://doi.org/10.1080/15213269.2018.1523014}
}

\noindent\hangindent=0.5cm\hangafter=1
Arango, L., Singaraju, S. P., \& Niininen, O. (2023). Consumer Responses
to AI-Generated Charitable Giving Ads. \emph{Journal of Advertising},
\emph{52}(4), 486--503.
\url{https://doi.org/10.1080/00913367.2023.2183285}

\noindent\hangindent=0.5cm\hangafter=1
Banks, J., \& Bowman, N. D. (2016). Avatars are (sometimes) people too:
Linguistic indicators of parasocial and social ties in player--avatar
relationships. \emph{New Media \& Society}, \emph{18}(7), 1257--1276.
\url{https://doi.org/10.1177/1461444814554898}

\noindent\hangindent=0.5cm\hangafter=1
Bartsch, A., Oliver, M. B., Nitsch, C., \& Scherr, S. (2018). Inspired
by the Paralympics: Effects of Empathy on Audience Interest in
Para-Sports and on the Destigmatization of Persons With Disabilities.
\emph{Communication Research}, \emph{45}(4), 525--553.
\url{https://doi.org/10.1177/0093650215626984}

\noindent
\parbox{\columnwidth}{%
\hangindent=0.5cm
\hangafter=1
Bartsch, A., Bürgel, C., Frey, F., Kretzschmar, S., \& Wassink, V.
(2026). Personal Testimonials and Empathy in Environmental Risk
Communication---Their Effects on Reflective Thoughts, Risk Perception,
and Behavioral Intentions. \emph{International Journal of
Communication}, \emph{20}, 744--767.
\url{https://doi.org/10.65476/14ysga13}

\noindent\hangindent=0.5cm\hangafter=1
Bartsch, A., \& Kloß, A. (2019). Personalized charity advertising. Can
personalized prosocial messages promote empathy, attitude change, and
helping intentions toward stigmatized social groups? \emph{International
Journal of Advertising}, \emph{38}(3), 345--363.
\url{https://doi.org/10.1080/02650487.2018.1482098}

\noindent\hangindent=0.5cm\hangafter=1
Batson, C. D., Lishner, D. A., \& Stocks, E. L. (2015). The
Empathy--Altruism Hypothesis. In D. A. Schroeder \& W. G. Graziano
(Eds.), \emph{The Oxford Handbook of Prosocial Behavior.} Oxford
University Press.
\url{https://doi.org/10.1093/oxfordhb/9780195399813.013.023}

\noindent
\hangindent=0.5cm
\hangafter=1
Batson, C. D., Polycarpou, M. P., Harmon-Jones, E., Imhoff, H. J.,
Mitchener, E. C., Bednar, L. L., Klein, T. R., \& Highberger, L. (1997).
Empathy and attitudes: Can feeling for a member of a stigmatized group
improve feelings toward the group? \emph{Journal of Personality and
Social Psychology}, \emph{72}(1), 105--118.
\url{https://doi.org/10.1037//0022-3514.72.1.105}}

\noindent\hangindent=0.5cm\hangafter=1
Bauermann, M., Rotthoff, T., Hallmen, T., Kunz, M., André, E., \&
Schindler, A.-K. (2025). Medical students\textquotesingle{} perceptions
of AI-based feedback and feedforward on communication skills in
doctor-patient consultation - an acceptance study in a video-based
simulation. \emph{Medical Education Online}, \emph{30}(1), 2592414.
\url{https://doi.org/10.1080/10872981.2025.2592414}

\noindent\hangindent=0.5cm\hangafter=1
Black Forest Labs. (2025, November 25). FLUX.2: Frontier visual
intelligence.
\href{https://www.ui-deref.de/r/?to=https://bfl.ai/blog/flux-2&tt1=ACKkWG5GIEtSCmPbCpaXts6fLnplqmTQnLUdQh1tNwVpFgdr6YYHax3WEqVC3p3ugPNL_uXm7zEaRYHa2VkLAGv-hof2kLfpTNWbW39Jrfb}{https://bfl.ai/blog/flux-2}

\noindent\hangindent=0.5cm\hangafter=1
Cihodaru-Ștefanache, Ș., \& Podina, I. R. (2025). The uncanny valley
effect in embodied conversational agents: A critical systematic review
of attractiveness, anthropomorphism, and uncanniness. \emph{Frontiers in
Psychology, 16}, 1625984.
\url{https://doi.org/10.3389/fpsyg.2025.1625984}

\noindent\hangindent=0.5cm\hangafter=1
Cohen, J., Atad, E., \& Mevorach, T. (2025). The Effects of Fear and
Shame in Health Testimonial Videos on Identification and Health Beliefs.
\emph{Journal of Media Psychology}, \emph{37}(1), 40--51.
\url{https://doi.org/10.1027/1864-1105/a000418}

\noindent\hangindent=0.5cm\hangafter=1
Cuff, B. M., Brown, S. J., Taylor, L., \& Howat, D. J. (2016). Empathy:
A Review of the Concept. \emph{Emotion Review}, \emph{8}(2), 144--153.
\url{https://doi.org/10.1177/1754073914558466}

\noindent\hangindent=0.5cm\hangafter=1
Distler, V., Abdrabou, Y., Dietz, F., \& Alt, F. (2023). Triggering
empathy out of malicious intent: The role of empathy in social
engineering attacks. \emph{Proceedings of the 2nd Empathy-Centric Design
Workshop}, 1--6. \url{https://doi.org/10.1145/3588967.3588969}

\noindent\hangindent=0.5cm\hangafter=1
Enli, G. (2015). \emph{Mediated Authenticity}. Peter Lang US.
\url{https://doi.org/10.3726/978-1-4539-1458-8}

\noindent\hangindent=0.5cm\hangafter=1
Freeman, G., Hu, Y., Panchanadikar, R., Hall, A. L., Schulenberg, K., \&
Li, L. (2024). "My Audience Gets to Know Me on a More Realistic Level":
Exploring Social VR Streamers' Unique Strategies to Engage with Their
Audiences. \emph{Extended Abstracts of the CHI Conference on Human Factors
in Computing Systems} (pp.~1--7). ACM.
\url{https://doi.org/10.1145/3613905.3651036}

\noindent\hangindent=0.5cm\hangafter=1
Frischlich, L. (2021). \#Dark inspiration: Eudaimonic entertainment in
extremist Instagram posts. \emph{New Media \& Society}, \emph{23}(3),
554--577. \url{https://doi.org/10.1177/1461444819899625}

\noindent\hangindent=0.5cm\hangafter=1
Gramigna, R. (2024). Preserving Anonymity: Deep-Fake as an
Identity-Protection Device and as a Digital Camouflage.
\emph{International Journal for the Semiotics of Law - Revue
Internationale De Sémiotique Juridique}, \emph{37}(3), 729--751.
\url{https://doi.org/10.1007/s11196-023-10079-y}

\noindent\hangindent=0.5cm\hangafter=1
Guo, J., Zhang, D., Liu, X., Zhong, Z., Zhang, Y., Wan, P., \& Zhang, D.
(2024). LivePortrait: Efficient portrait animation with stitching and
retargeting control. Github. \url{https://liveportrait.github.io}

\noindent
\parbox{\columnwidth}{%
\hangindent=0.5cm
\hangafter=1
Hayes, A. F. (2009). Beyond Baron and Kenny: Statistical Mediation
Analysis in the New Millennium. \emph{Communication Monographs},
\emph{76}(4), 408--420. \url{https://doi.org/10.1080/03637750903310360}}

\noindent\hangindent=0.5cm\hangafter=1
Hayes, A. F. (2022). \emph{Introduction to Mediation, Moderation, and
Conditional Process Analysis: A Regression-Based Approach} (3rd
Edition). The Guilford Press.

\noindent\hangindent=0.5cm\hangafter=1
Hecht, M., Kloß, A., \& Bartsch, A. (2022). Stopping the Stigma. How
Empathy and Reflectiveness Can Help Reduce Mental Health Stigma.
\emph{Media Psychology}, \emph{25}(3), 367--386.
\url{https://doi.org/10.1080/15213269.2021.1963991}

\noindent\hangindent=0.5cm\hangafter=1
Huang, Y., \& Gu, R. (2026). Unmasking entities: Expectancy violations
in VTubers' and virtual influencers' self-disclosure. \emph{Psychology
of Popular Media.} Advance online publication.
\url{https://doi.org/10.1037/ppm0000649}

\noindent\hangindent=0.5cm\hangafter=1
Huang, J., \& Jung, Y. (2022). Perceived authenticity of virtual
characters makes the difference. \emph{Frontiers in Virtual Reality},
\emph{3}, Article 1033709.
\url{https://doi.org/10.3389/frvir.2022.1033709}

\noindent\hangindent=0.5cm\hangafter=1
Huh, E., Merz, P., \& Von Sikorski, C. (2026). How Americans evaluate
fully AI-generated news presented by AI news anchors: The interplay of
AI attitudes, political ideology, and prior issue attitudes.
\emph{Computers in Human Behavior: Artificial Humans, 9}, 100388.
https://doi.org/10.1016/j.chbah.2026.100388

\noindent\hangindent=0.5cm\hangafter=1
Hyperbole. (2021, March 25). \textit{Frag einen Obdachlosen I Dominik über kalte Nächte, Rastlosigkeit und Gewalt auf der Straße. }YouTube. \href{https://www.youtube.com/watch?v=Cdsp8hxaWSs}{https://www.youtube.com/watch?v=Cdsp8hxaWSs}

\noindent\hangindent=0.5cm\hangafter=1
Hyperbole. (2022, May 26). \textit{Sandra Noraks Weg aus der (Zwangs-)Prostitution I Frag eine (Zwangs-)Prostituierte. }YouTube. \href{https://www.youtube.com/watch?v=PSyv1TGaIS8}{https://www.youtube.com/watch?v=PSyv1TGaIS8}

\noindent
\parbox{\columnwidth}{%
\hangindent=0.5cm
\hangafter=1
Khulusi, R., Lübke, S., Bürgel, C., Scheuermann, G., \& Bartsch, A.
(2026). Experimental evidence on perceptions of avatars in stigmatized
communication contexts. \emph{Digital Humanities} \emph{2026: Book of Abstracts}.
Zenodo. \url{https://doi.org/10.5281/zenodo.21495908}}

\noindent\hangindent=0.5cm\hangafter=1
Koles, B., Audrezet, A., Moulard, J. G., Ameen, N., \& McKenna, B.
(2024). The authentic virtual influencer: Authenticity manifestations in
the metaverse. \emph{Journal of Business Research}, \emph{170}, 114325.
\url{https://doi.org/10.1016/j.jbusres.2023.114325}

\noindent\hangindent=0.5cm\hangafter=1
Kraemer, A., Sukalla, F., \& Bartsch, A. (2023). \emph{Instagram for
\#recovery - eine qualitative Befragung von Bloggerinnen mit
Essstörungen.} \url{https://doi.org/10.21241/ssoar.88759}

\noindent\hangindent=0.5cm\hangafter=1
Krämer, N. C., \& Schäwel, J. (2020). Mastering the challenge of
balancing self-disclosure and privacy in social media. \emph{Current
Opinion in Psychology}, \emph{31}, 67--71.
\url{https://doi.org/10.1016/j.copsyc.2019.08.003}

\noindent
\parbox{\columnwidth}{%
\hangindent=0.5cm
\hangafter=1
Kučinskas, G. (2024). Negative effects of revealing AI involvement in
products: Mediation by authenticity and risk, moderation by trust in AI
and familiarity with AI. \emph{International Journal of Intelligent
Systems and Applications in Engineering, 12}(22s), 1530--1547.
\url{https://www.ijisae.org/index.php/IJISAE/article/view/6696}}

\noindent\hangindent=0.5cm\hangafter=1
Lee, E.-J. (2020). Authenticity Model of (mass-oriented)
computer-mediated communication: Conceptual explorations and testable
propositions. \emph{Journal of Computer-Mediated Communication, 25}(1),
60--73. https://doi.org/10.1093/jcmc/zmz025

\noindent\hangindent=0.5cm\hangafter=1
Lee, J. A., \& Eastin, M. S. (2021). Perceived authenticity of social
media influencers: scale development and validation. \emph{Journal of
Research in Interactive Marketing}, \emph{15}(4), 822--841.
\url{https://doi.org/10.1108/JRIM-12-2020-0253}

\noindent
\parbox{\columnwidth}{%
\hangindent=0.5cm
\hangafter=1
Lee, Y.-H., \& Yuan, C. W. (2025). The authenticity Paradox of political
AI Chatbots: Effects on candidate Credibility, social Presence, and
voting intentions. \emph{Telematics and Informatics}, \emph{103},
102339. \url{https://doi.org/10.1016/j.tele.2025.102339}}

\noindent\hangindent=0.5cm\hangafter=1
Li, Z., Pun, C.-M., Fang, C., Wang, J., \& Cun, X. (2025). PersonaLive!
Expressive portrait image animation for live streaming. \emph{arXiv}.
\href{https://www.ui-deref.de/r/?to=https://doi.org/10.48550/arXiv.2512.11253&tt1=BLcS_y59A_-YeGn4by5zza64Vv8EFdhzbF3j6-L8XftpFgdr6YYHa8gWB-_-oHjX-crQZbjUzNQaRYHa2VkLAGv-hof2kLfpTNWbW39Jrfb}{https://doi.org/10.48550/arXiv.2512.11253}

\noindent\hangindent=0.5cm\hangafter=1
Lin, J., \& Latoschik, M. E. (2022). Digital body, identity and
privacy in social virtual reality: A systematic review. \emph{Frontiers
in Virtual Reality}, \emph{3}, Article 974652.
https://doi.org/10.3389/frvir.2022.974652

\noindent
\parbox{\columnwidth}{%
\hangindent=0.5cm
\hangafter=1
Lind, S. J. (2025). Organic Passing in AI-Mediated Persuasion: How Perceived Humanness Shapes Business Communication Outcomes.\textit{ International Journal of Business Communication. }Advanced Online Publication. https://doi.org/10.1177/23294884251404888}

\noindent
\parbox{\columnwidth}{%
\hangindent=0.5cm
\hangafter=1
Lu, H., \& Li, M. (2025). Navigating dual stigmas on social media: How
self-disclosure strategies influence public attitudes toward sexual
minorities with mental disorders. \emph{New Media \& Society},
\emph{27}(12), 6756--6778.
\url{https://doi.org/10.1177/14614448241282604}}

\noindent\hangindent=0.5cm\hangafter=1
Lu, Y., Smit, E. G., \& Gillner, E. (2026). Stories to Fight
Stereotypes: Using Personal Narratives to Reduce Mental Illness Stigma.
\emph{Media Psychology}, \emph{29}(3), 459--483.
\url{https://doi.org/10.1080/15213269.2025.2519274}

\noindent\hangindent=0.5cm\hangafter=1
Luebke, S. M., \& Engelmann, I. (2023). Perceiving politicians as true
to themselves: Development and validation of the perceived political
authenticity scale. \emph{PLoS ONE}, \emph{18}(5), e0285344.
\url{https://doi.org/10.1371/journal.pone.0285344}

\noindent\hangindent=0.5cm\hangafter=1
Maares, P., Banjac, S., \& Hanusch, F. (2021). The labour of visual
authenticity on social media: Exploring producers' and audiences'
perceptions on Instagram. \emph{Poetics}, \emph{84}, 101502.
\url{https://doi.org/10.1016/j.poetic.2020.101502}

\noindent\hangindent=0.5cm\hangafter=1
Maloney, D., Zamanifard, S., \& Freeman, G. (2020). Anonymity vs.
familiarity: Self-disclosure and privacy in social virtual reality.
\emph{26th ACM Symposium on Virtual Reality Software and Technology},
1--9. https://doi.org/10.1145/3385956.3418967

\noindent\hangindent=0.5cm\hangafter=1
Miao, F., Kozlenkova, I. V., Wang, H., Xie, T., \& Palmatier, R. W.
(2022). An Emerging Theory of Avatar Marketing. \emph{Journal of
Marketing}, \emph{86}(1), 67--90.
\url{https://doi.org/10.1177/0022242921996646}

\noindent\hangindent=0.5cm\hangafter=1
Mori, M., MacDorman, K., \& Kageki, N. (2012). The uncanny valley.
\emph{IEEE Robotics \& Automation Magazine, 19}(2), 98--100.
https://doi.org/10.1109/MRA.2012.2192811

\noindent\hangindent=0.5cm\hangafter=1
Nah, H. S. (2022). The appeal of ``real'' in parasocial interaction: The
effect of self-disclosure on message acceptance via perceived
authenticity and liking. \emph{Computers in Human Behavior}, \emph{134},
107330. \url{https://doi.org/10.1016/j.chb.2022.107330}

\noindent
\parbox{\columnwidth}{%
\hangindent=0.5cm
\hangafter=1
Nass, C., \& Moon, Y. (2000). Machines and mindlessness: Social
responses to computers. \emph{Journal of Social Issues, 56}(1), 81--103.
\url{https://doi.org/10.1111/0022-4537.00153}}

\noindent
\parbox{\columnwidth}{%
\hangindent=0.5cm
\hangafter=1
Nowak, K. L., \& Fox, J. (2018). Avatars and computer-mediated
communication: A review of the definitions, uses, and effects of digital
representations on communication. \emph{Review of Communication
Research}, \emph{6}, 30--53.
\url{https://doi.org/10.12840/issn.2255-4165.2018.06.01.015}}

\noindent\hangindent=0.5cm\hangafter=1
Ohanian, R. (1990). Construction and Validation of a Scale to Measure
Celebrity Endorsers\textquotesingle{} Perceived Expertise,
Trustworthiness, and Attractiveness. \emph{Journal of Advertising},
\emph{19}(3), 39--52.
\url{https://doi.org/10.1080/00913367.1990.10673191}

\noindent\hangindent=0.5cm\hangafter=1
Oliver, M. B., Dillard, J. P., Bae, K., \& Tamul, D. J. (2012). The
Effect of Narrative News Format on Empathy for Stigmatized Groups.
\emph{Journalism \& Mass Communication Quarterly}, \emph{89}(2),
205--224. \url{https://doi.org/10.1177/1077699012439020}

\noindent
\parbox{\columnwidth}{%
\hangindent=0.5cm
\hangafter=1
Ouhnni, H., Btissam, A., Meryam, B., El Bouchti, K., Seghroucheni Yassine, Z., Lagmiri, S. N., Rigalma, B., \& Ziti, S. (2025). The evolution of virtual identity: a systematic review of avatar customization technologies and their behavioral effects in VR environments. \emph{Frontiers in Virtual Reality, 6}, Article 1496128. \url{https://doi.org/10.3389/frvir.2025.1496128}}

\noindent\hangindent=0.5cm\hangafter=1
Pawelec, M. (2025). Decent deepfakes? Professional deepfake developers’ ethical considerations and their governance potential. \emph{AI and Ethics, 5}(3), 2641–2666. \url{https://doi.org/10.1007/s43681-024-00542-2}

\noindent\hangindent=0.5cm\hangafter=1
Rakesh, V. K., Mazumdar, S., Maity, R. P., Pal, S., Das, A., \& Samanta, T. (2026). Advancements in talking head generation: a comprehensive review of techniques, metrics, and challenges. \emph{The Visual Computer, 42}(1).  \url{https://doi.org/10.1007/s00371-025-04232-w}

\noindent\hangindent=0.5cm\hangafter=1
Rosseel, Y. (2012). lavaan: An R Package for Structural Equation
Modeling. \emph{Journal of Statistical Software}, \emph{48}(2).
\url{https://doi.org/10.18637/jss.v048.i02}

\noindent
\parbox{\columnwidth}{%
\hangindent=0.5cm
\hangafter=1
Roth, D., Bloch, C., Schmitt, J., Frischlich, L., Latoschik, M. E., \&
Bente, G. (2019). Perceived Authenticity, Empathy, and Pro-social
Intentions evoked through Avatar-mediated Self-disclosures.
\emph{Proceedings of Mensch Und Computer 2019}, 21--30.
\url{https://doi.org/10.1145/3340764.3340797}}

\noindent\hangindent=0.5cm\hangafter=1
Sahay, M., Patil, K. P., \& Patil, S. (2026). Consumer responses to
AI-generated influencers versus human influencers: The roles of trust,
authenticity, and purchase intention. \emph{Journal of Intelligent
Decision Making and Information Science, 3}(2s), 251--276.
\url{https://doi.org/10.59543/jidmis.v3.641}

\noindent
\parbox{\columnwidth}{%
\hangindent=0.5cm
\hangafter=1
Schepman, A., \& Rodway, P. (2023). The General Attitudes towards
Artificial Intelligence Scale (GAAIS): Confirmatory Validation and
Associations with Personality, Corporate Distrust, and General Trust.
\emph{International Journal of Human--Computer Interaction},
\emph{39}(13), 2724--2741.
\url{https://doi.org/10.1080/10447318.2022.2085400}}

\noindent
\parbox{\columnwidth}{%
\hangindent=0.5cm
\hangafter=1
\noindent\hangindent=0.5cm\hangafter=1
Seufert, C., Oberdörfer, S., Roth, A., Grafe, S., Lugrin, J.-L., \& Latoschik, M. E. (2022). Classroom management competency enhancement for student teachers using a fully immersive virtual classroom. \emph{Computers \& Education, 179}, 104410. \url{https://doi.org/10.1016/j.compedu.2021.104410}}

\noindent\hangindent=0.5cm\hangafter=1
Shen, L. (2010). Mitigating Psychological Reactance: The Role of
Message-Induced Empathy in Persuasion. \emph{Human Communication
Research}, \emph{36}(3), 397--422.
\url{https://doi.org/10.1111/j.1468-2958.2010.01381.x}

\noindent\hangindent=0.5cm\hangafter=1
SkyReels-AI (2025). Skyreels V1: Human-Centric Video Foundation Model.
GitHub. \url{https://github.com/SkyworkAI/SkyReels-V1}

\noindent\hangindent=0.5cm\hangafter=1
Slupphaug, K. S., Mehmetoglu, M., \& Mittner, M. (2025). modsem: An R
Package for Estimating Latent Interactions and Quadratic Effects.
\emph{Structural Equation Modeling: A Multidisciplinary Journal},
\emph{32}(4), 717--729.
\url{https://doi.org/10.1080/10705511.2024.2417409}

\noindent\hangindent=0.5cm\hangafter=1
Um, N. (2023). Predictors affecting effects of virtual influencer
advertising among college students. \emph{Sustainability, 15}(8), 6388.
\url{https://doi.org/10.3390/su15086388}

\noindent\hangindent=0.5cm\hangafter=1
Uthappa, N. R. (2017). Moving Closer: Speakers with Mental Disabilities,
Deep Disclosure, and Agency through Vulnerability. \emph{Rhetoric
Review}, \emph{36}(2), 164--175.
\url{https://doi.org/10.1080/07350198.2017.1282225}

\noindent\hangindent=0.5cm\hangafter=1
Watts, J. (2025). Distinguishing Testimonials from Narratives:
Advocating for Testimonial Messages in Health Communication. In L. B.
Carper (Ed.), \emph{Innovative Approaches to Narratives in Health
Communication} (3-21). Vernon Press.

\noindent\hangindent=0.5cm\hangafter=1
Watts, J., Slater, M. D., \& Moyer-Gusé, E. (2025). Affective Responses
to Counter-Attitudinal Testimonials Drive Persuasive Effects: The Case
of Physician-Assisted Suicide. \emph{Communication Research},
\emph{52}(5), 626--648. \url{https://doi.org/10.1177/00936502231198551}

\noindent
\parbox{\columnwidth}{%
\hangindent=0.5cm
\hangafter=1
Weatherald, N. (2022). \emph{Reinventing the blurry oval: Practitioner
perceptions of deepfakes as a tool for anonymisation in documentary film
and video journalism} {[}Master\textquotesingle s Thesis{]}. Charles
University.
\url{https://dspace.cuni.cz/bitstream/handle/20.500.11956/177077/120428366.pdf}}

\noindent\hangindent=0.5cm\hangafter=1
Wood, A. M., Linley, P. A., Maltby, J., Baliousis, M., \& Joseph, S.
(2008). The authentic personality: A theoretical and empirical
conceptualization and the development of the Authenticity Scale.
\emph{Journal of Counseling Psychology}, \emph{55}(3), 385--399.
\url{https://doi.org/10.1037/0022-0167.55.3.385}

\noindent\hangindent=0.5cm\hangafter=1
Wu, Y. (2025). \emph{Avatars in Virtual Live Streaming: Identity,
Authenticity and Interaction} {[}Thesis{]}. Syracuse University.
\url{https://surface.syr.edu/thesis/927}

\noindent\hangindent=0.5cm\hangafter=1
Xie, R., Chen, S. F., Birnstiel, S., \& Morschheuser, B. (2026).
Self-Disclosure in Metaverse Mental Healthcare: The Role of Avatars. In
T. Bui (Ed.), \emph{Proceedings of the 59th Hawaii International
Conference on System Sciences.}
\url{https://doi.org/10.24251/HICSS.2026.354}

\noindent
\parbox{\columnwidth}{%
\hangindent=0.5cm
\hangafter=1
\noindent\hangindent=0.5cm\hangafter=1
Yang, H., Macdonald, S., Khamis, M., \& Hirskyj-Douglas, I. (2026).
Wearing Many Avatars: How Users Express, Shift and Perceive Identity
Across Contexts in Social VR. In \emph{Proceedings of the 2026 CHI
Conference on Human Factors in Computing Systems} (pp. 1--13). ACM.
https://doi.org/10.1145/3772318.3790447}

\noindent\hangindent=0.5cm\hangafter=1
Zhang, L. (2023). Fooocus GitHub. \url{https://github.com/lllyasviel/Fooocus}

\end{document}